# Exceptionally low thermal conductivity of ultra-thin amorphous $SrTiO_3$ films on Si substrate

*D. G. Jeong*[1,2], *Yeon Jong Jin*[1], *D. J. Kim*[3], *Catherine Dubourdieu*[3,4], *and Jong Seok Lee*[1,2]

[1]Department of Physics and Photon Science, Gwangju Institute of Science and Technology (GIST), Gwangju 61005, Korea

[2]Department of Physics, Korea Advanced Institute of Science and Technology (KAIST), Daejeon 34141, Korea

[3]Helmholtz-Zentrum Berlin für Materialien und Energie GmbH, Hahn-Meitner Platz 1, 14109 Berlin, Germany

[4]Freie Universität Berlin, Physical and Theoretical Chemistry, Arnimallee 22, 14195 Berlin, Germany

## Abstract

Amorphous solids exhibit unique thermal transport properties that are attractive for exploring fundamental aspects of thermal physics and also for nanoelectronic applications. Although strontium titanate ($SrTiO_3$) is integrated on silicon in oxide electronics and its amorphous form is used in resistive-switching devices, the heat transport mechanisms of amorphous $SrTiO_3$ remain poorly understood. We employ time-domain thermoreflectance to measure the thermal conductivity and thermal boundary conductance of ultrathin (2–8 nm) crystalline and amorphous $SrTiO_3$ (c- and a-$SrTiO_3$) films that are sandwiched between a Pt transducer and a Si substrate. For c-$SrTiO_3$, the thermal conductivity is estimated to be ~2 W $m^{-1}$ $K^{-1}$, which is lower than the bulk value due to boundary scattering. Changes in the structural network and reduced packing density in a-$SrTiO_3$ may contribute to the exceptionally low thermal conductivity through enhanced anharmonic vibrations and vibrational scattering. Interestingly, the apparent thermal conductivity of the Si substrate varies with the crystallinity and thickness of the overlying $SrTiO_3$ layer. This variation does not correlate directly with the effective thermal boundary conductance and may instead be related to the spectral phonon transmission from Pt into Si, which depends on the interfacial characteristics. These results suggest that understanding nanoscale thermal transport in amorphous materials and multilayer heterostructures requires consideration of not only phonon scattering within interfacial films but also the spectral characteristics of phonons transmitted across interfaces.

# 1. Introduction

Thermal transport in amorphous solids continues to draw attention because the standard particle model that works well for crystalline solids is insufficient to explain heat flow in a disordered system. Early measurements by Cahill and Pohl showed that many amorphous materials approach a minimum thermal conductivity estimated by assuming that the phonon mean free path is limited to half its wavelength, highlighting the limitation of classical phonon pictures[1]. Later, theoretical work by Allen and Feldman proposed that non-propagating vibrational modes known as diffusons can carry most of the heat in such disordered environments[2]. Building on this picture, Agne *et al*. proposed a diffuson-mediated thermal conductivity limit, $\kappa_{\text{diff}}$, determined by the atomic number density and the average vibrational frequency. When estimated from the longitudinal and transverse sound velocities, $\kappa_{\text{diff}}$ is, on average, about 37% lower than the Cahill–Watson–Pohl minimum thermal conductivity[3]. More recent experiments and simulations have clarified that heat flow in amorphous solids usually results from the combined action of propagating, diffusive, and localized vibrational modes[4], leaving the connection between atomic structure and thermal behavior an active research topic. Understanding heat transport in disordered solids is also relevant to semiconductor devices, where spatially confined heat dissipation can strongly influence device performance[5].

Among transition metal oxides, amorphous strontium titanate ($SrTiO_3$) stands out for its potential integration with Si without lattice-matching constraints, while $SrTiO_3$ itself is widely used in oxide electronics as a substrate, a dielectric layer, and an interface buffer layer[6–9]. In bipolar resistive-switching devices, amorphous $SrTiO_3$ (a-$SrTiO_3$) supports the formation and rupture of oxygen-vacancy filaments that allow repeatable switching between high- and low-resistive states[10]. Structural studies show that the ordered octahedral network in crystalline $SrTiO_3$ (c-$SrTiO_3$) turns into a disordered mixture of octahedral and tetrahedral units in the amorphous phase (Fig. 1a) together with a clear drop in density by about 25%, which are expected to reshape vibrational spectra and heat-transport pathways[11]. However, how these changes influence thermal transport of a-$SrTiO_3$ remains poorly understood.

In this work, we investigate thermal transport across ultrathin a-$SrTiO_3$ films placed between a Pt transducer layer and a Si (100) substrate. We observe ultralow thermal conductivity of a-$SrTiO_3$ thin films, with effective values for the 2 and 4 nm films below the diffuson limit of Agne *et al*.[3] and the Cahill–Watson–Pohl minimum thermal conductivity[12]. This observation indicates that structural disorder and nanoscale confinement strongly suppress heat transport in ultrathin a-$SrTiO_3$, making phonon propagation highly inefficient. We also discuss how the crystallinity and thickness of these $SrTiO_3$ layers can influence the apparent thermal conductivity of the Si substrate, which we interpret in terms of the frequency-dependent phonon transmission across the $SrTiO_3$ films into Si.

## 2. Results and Discussion

### 2.1 Structural Characterization of c-$SrTiO_3$ and a-$SrTiO_3$ Films

Figure 1b shows representative transmission electron microscopy images revealing the crystalline and amorphous natures of the $SrTiO_3$ thin films. Cross-sectional transmission electron microscopy images of all six samples give a Pt transducer thickness of about 92 nm (Supplementary Information S1). Whereas the crystalline and amorphous forms of $SrTiO_3$ are successfully realized, the 8 nm film grown under the amorphous conditions is partially crystalline (Supplementary Information S2). The energy-dispersive X-ray spectroscopy line profiles reveal the presence of an interlayer (1–2 nm) at the $SrTiO_3$/Si interface, which is assigned to either $SiO_x$ or a SrTiSiO silicate (Supplementary Information S2).

### 2.2 Effective Thermal Boundary Conductance

We experimentally investigate crystallinity-dependent thermal transport across the $SrTiO_3$ films using the time-domain thermoreflectance technique[13]. Figure 2a presents a schematic of the measurement setup. Figure 2b shows two sets of time-domain thermoreflectance phase results as a function of the pump-probe time delay for 4 nm thick c-$SrTiO_3$ and a-$SrTiO_3$ films. The overall behaviors are similar, but the signals for a-$SrTiO_3$ lie above those for c-$SrTiO_3$. We solve the heat diffusion equations with a multi-stack geometry model[14] and determine the effective thermal boundary conductance $G_{\mathrm{eff}}$ (Supplementary Information S3 and S4); we here treat the $SrTiO_3$ layer together with the two interfaces of Pt/$SrTiO_3$ and $SrTiO_3$/Si as a single effective interfacial layer[15].

Figures 2c and 2d show the $G_{\mathrm{eff}}$ values of the c-$SrTiO_3$ layers and a-$SrTiO_3$ layers, respectively. For each sample, the $G_{\mathrm{eff}}$ values remain nearly constant across different modulation frequencies $f_{\mathrm{EOM}}$. This consistency indicates that the measurements are robust and reliable for these samples. For the 2 nm thick samples, $G_{\mathrm{eff}}$ is comparable between c-$SrTiO_3$ and a-$SrTiO_3$. As the $SrTiO_3$ film thickness increases, $G_{\mathrm{eff}}$ decreases in both systems. Notably, the reduction in $G_{\mathrm{eff}}$ with increasing thickness is more pronounced in a-$SrTiO_3$ than in c-$SrTiO_3$, indicating a lower thermal conductivity in the amorphous phase.

## 2.3 Series Resistor Analysis of Thickness-Dependent Thermal Boundary Resistance

In Fig. 3a, we present the thermal boundary resistance $1/G_{\mathrm{eff}}$, averaged over the five modulation frequencies for both c- and a-$SrTiO_3$. They exhibit systematic thickness-dependent variations. In particular, the increase in $1/G_{\mathrm{eff}}$ with thickness indicates a contribution of the $SrTiO_3$ layer itself to the thermal boundary resistance. We hence adopt the simple thermal series resistor model to account for such thickness-dependent thermal boundary resistance,

$$\frac{1}{G_{\mathrm{eff}}} = \frac{1}{G_{\mathrm{Pt/SrTiO_3}}} + \frac{d}{\kappa_{\mathrm{SrTiO_3}}} + \frac{1}{G_{\mathrm{SrTiO_3/Si}}} = \frac{1}{G_{d=0}} + \frac{d}{\kappa_{\mathrm{SrTiO_3}}}.$$

Here, the total interfacial thermal resistance ($1/G_{d=0}$) consists of the resistances at the Pt/$SrTiO_3$ interface ($1/G_{\mathrm{Pt/SrTiO_3}}$) and at the $SrTiO_3$/Si interface ($1/G_{\mathrm{SrTiO_3/Si}}$). Note that $1/G_{\mathrm{SrTiO_3/Si}}$ includes the contribution of the interlayer ($SiO_x$ or SrTiSiO silicate) formed at the $SrTiO_3$/Si interface. The $SrTiO_3$ layer also contributes to the thermal boundary resistance through the thermal resistance $d/\kappa_{\mathrm{SrTiO_3}}$. For a-$SrTiO_3$, we exclude the 8 nm a-$SrTiO_3$ film from the series resistor model analysis because its partial crystallinity was confirmed (Supplementary Information S2).

The y-intercept and the inverse slope of the linear fit give $G_{d=0}$ and $\kappa_{\mathrm{SrTiO_3}}$, respectively, for c-$SrTiO_3$ and a-$SrTiO_3$ (Figs. 3b and 3c). We first examine $G_{d=0}$. The $G_{d=0}$ of a-$SrTiO_3$ (~150 MW $m^{-2}$ $K^{-1}$) is approximately twice as large as that of c-$SrTiO_3$ (~70 MW $m^{-2}$ $K^{-1}$). The measured values are comparable to the $G_{d=0}$ values reported for Al/oxide/Si structures with atomic-layer-deposited oxide layers[16], which are 144.5 ($Al_2O_3$), 110.7 ($HfO_2$), and 124.8 ($TiO_2$) MW $m^{-2}$ $K^{-1}$. The enhancement of $G_{d=0}$ for the amorphous materials can be attributed to stronger interfacial bonding that improves elastic phonon transmission and increased anharmonicity that promotes inelastic transmission[17]. In a-$SrTiO_3$, amorphization and the associated reduction in mass density lead to lower Sr and Ti coordination numbers and broader distributions of Ti–O bond lengths and O–Ti–O bond angles[11]. Similar structural disorder in amorphous Si has been linked to faster anharmonic decay of vibrational states compared to crystalline Si[18,19], suggesting that enhanced anharmonicity in a-$SrTiO_3$ may promote inelastic phonon transmission and thus contribute to the higher $G_{d=0}$ of a-$SrTiO_3$ relative to c-$SrTiO_3$.

## 2.4 Thermal Conductivity of Ultrathin $SrTiO_3$ Films

The thermal conductivity of the c-$SrTiO_3$ films is about 2 W $m^{-1}$ $K^{-1}$. This value is much smaller than the bulk value of ~11.5 W $m^{-1}$ $K^{-1}$ and can be explained by phonon boundary scattering[20]. Interestingly, the thermal conductivity of the a-$SrTiO_3$ thin film is determined to be as low as ~0.26 W $m^{-1}$ $K^{-1}$, which is among the lowest reported for typical amorphous materials including a-GeTe (0.20 W $m^{-1}$ $K^{-1}$) and a-$Sb_2Te_3$ (0.23 W $m^{-1}$ $K^{-1}$)[21,22].

We compare this exceptionally low thermal conductivity of a-$SrTiO_3$ with two minimum-conductivity models for disordered solids, namely the phonon-based Cahill–Watson–Pohl model[12] and the diffuson-based model of Agne *et al*.[3]. Although both models are defined for bulk materials, we apply them to our films by assuming that quasi-ballistic transport is negligible. This assumption is supported by the nearly linear thickness dependence of the thermal resistance of a-$SrTiO_3$ and by similar linear behavior reported for amorphous Si and Ge films with thicknesses down to 3 and 4 nm, respectively[23]. The Cahill–Watson–Pohl model[12] gives the lowest possible thermal conductivity $\kappa_{\min}$ when the phonon mean free path equals half the phonon wavelength, and its expression is given as

$$\kappa_{\min} = \left(\frac{\pi}{6}\right)^{\frac{1}{3}} k_B n^{\frac{2}{3}} \sum_{p=\mathrm{TA}_1,\mathrm{TA}_2,\mathrm{LA}} v_p \left(\frac{T}{\theta_p}\right)^2 \int_0^{\frac{\theta_p}{T}} \frac{x^3 e^x}{(e^x - 1)^2} dx .$$

Here, $n$ is the atomic number density, $v_p$ is the sound velocity of polarization $p$ (two transverse and one longitudinal), and $\theta_p$ is given by $v_p \left(\frac{\hbar}{k_B}\right) (6\pi^2 n)^{\frac{1}{3}}$. In the calculation, we accounted for the reduced density of the amorphous state by assuming an amorphous-to-crystalline density ratio, $\rho_a/\rho_c$, of 0.75 and adjusted $n$ accordingly (Supplementary Information S5). This ratio corresponds to the optimal density predicted by ab initio models of a-$SrTiO_3$ ($0.75\rho_c$)[11] and lies at the upper end of the ratios obtained from X-ray reflectivity measurements on amorphous $SrTiO_3$ films (3.70–3.85 g $cm^{-3}$ versus 5.13 g $cm^{-3}$ for single crystals)[24]. Because no sound velocity has been reported for a-$SrTiO_3$, we considered it as 0.7 times the c-$SrTiO_3$ value[25]. With these inputs, we obtain $\kappa_{\min}$ = 0.94 W $m^{-1}$ $K^{-1}$. Interestingly, our experimental result of 0.26 W $m^{-1}$ $K^{-1}$ is much smaller than $\kappa_{\min}$. The diffuson-based model of Agne *et al*.[3]

assumes that all vibration modes contribute to heat transport as diffusons, yielding the following expression for the diffuson limit $\kappa_{\mathrm{diff}}$:

$$\kappa_{\mathrm{diff}} = \frac{k_B}{2\pi^3 n^{2/3} {v_s}^3} \left(\frac{k_B T}{\hbar}\right)^4 \int_0^{0.95\theta_D/T} \frac{x^5 e^x}{(e^x - 1)^2} dx.$$

Here, $\hbar$ is the reduced Planck constant, $k_{\mathrm{B}}$ is the Boltzmann constant, $T$ is the temperature, $v_{\mathrm{s}} = (v_{\mathrm{L}} + 2v_{\mathrm{T}})/3$ is the average of the longitudinal ($v_{\mathrm{L}}$) and transverse sound velocities ($v_{\mathrm{T}}$), and $\theta_{\mathrm{D}} = (\hbar v_{\mathrm{s}}/k_{\mathrm{B}})(6\pi^2 n)^{1/3}$ is the Debye temperature. The integral is truncated at $0.95\theta_{\mathrm{D}}/T$, as in the truncated Debye model of Agne *et al*.[3]. Using the same $n$ and sound velocities as for $\kappa_{\mathrm{min}}$ (Supplementary Information S5), we obtain $\kappa_{\mathrm{diff}} = 0.59$ W $m^{-1}$ $K^{-1}$ at 300 K. The experimental value of a-$SrTiO_3$ still lies below $\kappa_{\mathrm{diff}}$.

Several other amorphous materials, such as Si, Ge, $SiO_2$, GeTe, and $Sb_2Te_3$, exhibit thermal conductivities higher than or comparable to their respective $\kappa_{\mathrm{min}}$ or $\kappa_{\mathrm{diff}}$ values (Supplementary Table S2). Interestingly, anomalously low thermal conductivity falling below the Cahill–Watson–Pohl minimum value has been reported for amorphous silicon subject to phase engineering through rapid compression and decompression[26]. This behavior has been attributed to undercoordinated Si sites that create shallow local potentials and rattling-like vibrations, resulting in strong anharmonicity[26]. A similar mechanism involving strong anharmonicity has been identified as the origin of ultralow thermal conductivity in several crystalline materials[27,28]. For example, the exceptionally low thermal conductivity of metal halide perovskites has been attributed to strong lattice anharmonicity and bonding softness[27], whereas that of quaternary selenides has been attributed to weakly bonded Ag–Ag dimers[28]. In both crystalline examples, the strong anharmonicity is associated with weak or soft bonding. First-principles calculations of a-$SrTiO_3$ show that amorphization reduces the effective coordinations of Sr and Ti by 49% and 28%, respectively, and broadens the distributions of bond lengths and O–Ti–O angles[11].

Like the undercoordinated Si sites in amorphous silicon[26] and the weakly bonded Ag–Ag dimers[28], these weakly bonded, undercoordinated cation sites may sit in shallow local potentials and undergo large-amplitude, anharmonic vibrations that scatter the vibrational modes carrying heat. This mechanism could explain why the thermal conductivity of a-$SrTiO_3$ falls below both $\kappa_{min}$ and $\kappa_{diff}$, although the anharmonicity of a-$SrTiO_3$ was not examined directly in this work.

## 2.5 Apparent Thermal Conductivity of the Si Substrate

Figures 4a and 4b show the apparent thermal conductivity of the Si substrate ($\kappa_{app}$) for the c-$SrTiO_3$ and a-$SrTiO_3$ samples. Here, $\kappa_{app}$ refers to the effective thermal conductivity extracted by fitting the measured time-domain thermoreflectance signals using a conventional Fourier heat diffusion model. This value remains independent of $f_{EOM}$ except for the 8 nm a-$SrTiO_3$ film, for which $\kappa_{app}$ decreases by about 30% as $f_{EOM}$ increases. All samples show average values lower than the bulk thermal conductivity of Si ($\kappa_{Si}$), and the average value differs among samples. Because the same Si substrate was used for all samples, these variations suggest that the extracted $\kappa_{app}$ reflects not only the thermal properties of Si but also the influence of the overlying film and interfaces.

Importantly, our results indicate that the effective thermal boundary conductance $G_{eff}$ is not a primary factor affecting the variation of $\kappa_{app}$. Figure 4c compares the reported values of $G_{eff}$ and $\kappa_{app}$ for Si measured with different metal transducers[29]. Although $\kappa_{app}$ deviates from $\kappa_{Si}$, no correlation with $G_{eff}$ is observed. A similar lack of correlation is found for Pt and Pd transducers and for Au transducers on Ti layers of varying thickness, for which $\kappa_{app}$ changes independently of $G_{eff}$. The results for our samples are included in the gray dashed box in Fig. 4c. The open circles indicate the averages of $\kappa_{app}$ and $G_{eff}$ over the five modulation frequencies, and the top and bottom of each rectangle mark the maximum and minimum $\kappa_{app}$ among these frequencies (the rectangle width is for visibility only). $\kappa_{app}$ varies with $SrTiO_3$ thickness and crystallinity but does not correlate directly with $G_{eff}$. These results suggest that $\kappa_{app}$, although affected by the adjacent layer, is not governed simply by the overall interfacial conductance. Rather, the microscopic interfacial properties that control phonon transmission would play an important role[30].

To explain the sensitivity of $\kappa_{app}$ to the interface, we consider the spectral content of the heat flux transmitted into Si. In our measurements, $G_{eff}$ arises from phonon transmission and reflection governed by scattering within and across the $SrTiO_3$ layer. For example, the layer thickness can influence $G_{eff}$ through the wavelengths of the transmitted phonons and through possible high-frequency localized modes[31]. Frequency-dependent phonon transmission across the interface can therefore shape the spectrum of the heat flux injected into Si, as illustrated schematically in Fig. 4d. Recently, Hua *et al*. demonstrated that the spectral content of the heat source plays an important role in describing the thermal conduction in the medium[30]. In addition, our calculations based on the phonon Boltzmann transport equation show that an increase in the transmission of low-frequency phonons with long mean free paths leads to a higher predicted $\kappa_{app}$, which can even exceed the bulk value[32]. The $\kappa_{app}$ values larger than $\kappa_{Si}$ observed for the Ru and Al cases in Fig. 4c may be examples of such cases. The lowest average $\kappa_{app}$ of Si accompanied by its strong $f_{EOM}$ dependence for the 8 nm a-$SrTiO_3$ film can be related to the pronounced effect on the phonon spectrum via localized modes[31]; when the spectrum shifts toward high-frequency phonons by bridging heat flow at the phonon frequency of localized modes, the apparent value can drop, matching the measured lowest average $\kappa_{app}$. These findings highlight the importance of spectral phonon transmission across interfaces in interpreting not only $G_{eff}$ but also $\kappa_{app}$. A more detailed analysis of this spectral effect will be addressed in future work.

# 3. Conclusions

In summary, we investigated crystallinity-dependent thermal transport across ultrathin $SrTiO_3$ films using time-domain thermoreflectance measurements. By analyzing the effective thermal boundary conductance based on a thermal series resistor model, we found that amorphous $SrTiO_3$ has an ultralow effective thermal conductivity of 0.26 W $m^{-1}$ $K^{-1}$, below both the Cahill–Watson–Pohl minimum thermal conductivity and the diffuson limit of Agne *et al*., while showing a higher interfacial thermal conductance than c-$SrTiO_3$. The ultralow thermal conductivity of a-$SrTiO_3$ may concentrate Joule heating within the film, which is relevant to the thermal design of Si-compatible devices such as a-$SrTiO_3$ resistive-switching memories[10]. In addition, the apparent thermal conductivity of the Si substrate varies with the crystallinity and thickness of the $SrTiO_3$ layer but does not correlate directly with the thermal boundary conductance. This behavior suggests that the $SrTiO_3$ layer modifies the spectral heat transmission into Si, highlighting the importance of both intrinsic film properties and interfacial spectral characteristics in determining the thermal transport across the ultrathin oxide/Si interface.

# 4. Experimental Section

## 4.1 Sample Preparation

$SrTiO_3$ films with thicknesses of 2, 4, and 8 nm were grown in both crystalline and amorphous phases on intrinsic Si substrates by molecular beam epitaxy[33–35]. Two-inch Si wafers were loaded into a load-lock chamber immediately after UV/$O_3$ cleaning at 100 °C for 10 min. After degassing at 200 °C for 2 h, the wafers were transferred to the reactor. The native $SiO_x$ layer was removed by Sr-assisted annealing at 870 °C under vacuum. The bare Si surface was then passivated with a $SrSi_2$ Zintl phase by depositing half a monolayer of Sr and annealing at 670 °C under vacuum. The 2, 4, and 8 nm c-$SrTiO_3$ layers were grown by codepositing Sr and Ti at a substrate temperature of 380 °C under an $O_2$ partial pressure of $5 \times 10^{-8}$ Torr and were then crystallized at 490 °C for 20 min under ultrahigh vacuum. The 2, 4, and 8 nm a-$SrTiO_3$ layers were grown in the same way but at a substrate temperature of 150 °C and without the crystallization step. As noted above, the 8 nm film grown under these conditions is partially crystalline. A Pt transducer layer (~92 nm thick, as determined by cross-sectional transmission electron microscopy; Supplementary Information S1) was then deposited by electron-beam evaporation. Energy-dispersive X-ray spectroscopy showed no detectable diffusion of Pt into the $SrTiO_3$ films (Supplementary Information S2).

## 4.2 Time-domain thermoreflectance Measurements

Thermal transport across the $SrTiO_3$ films was investigated by time-domain thermoreflectance[13], using the setup shown in Fig. 2a. A pulsed laser beam with a repetition rate of $f_{\mathrm{rep}}$ = 80.1 MHz is split into pump and probe beams. The pump beam passes through an electro-optic modulator (EOM), which modulates its amplitude sinusoidally at a frequency $f_{\mathrm{EOM}}$. Upon absorption by the Pt transducer layer, the modulated pump beam induces periodic heating. The resulting temperature oscillation contains components at frequencies $f_{\mathrm{th}} = |f_{\mathrm{EOM}} \pm mf_{\mathrm{rep}}|$, where $m$ is an integer ranging from $-\infty$ to $\infty$. The heat then propagates through the Pt/$SrTiO_3$ interface, the $SrTiO_3$ film of thickness $d$, and the $SrTiO_3$/Si interface before reaching the Si substrate. Because an interlayer is present at the $SrTiO_3$/Si interface (Supplementary Information S2), this interface comprises the $SrTiO_3$/interlayer interface, the interlayer itself, and the interlayer/Si interface. The probe pulse, arriving after a controlled delay time, detects the resulting thermoreflectance change at the Pt surface.

## 4.3 Thermal Model and Data Analysis

The data were analyzed by solving the heat diffusion equations for a multilayer stack model[14]. Because the $SrTiO_3$ film thickness is less than 1/4.24 of the thermal penetration depth in the film (49 nm for c-$SrTiO_3$ and 17 nm for a-$SrTiO_3$), the film and the Pt/$SrTiO_3$ and $SrTiO_3$/Si interfaces were treated together as a single effective interfacial layer[15]. A Pt thickness of 92 nm was used for all samples in the model, consistent with the cross-sectional transmission electron microscopy measurements (Supplementary Information S1). The effective thermal boundary conductance $G_{eff}$ and the apparent thermal conductivity of the Si substrate $\kappa_{app}$ were treated as free parameters and determined by least-squares fitting. Both parameters remain weakly correlated over the entire delay-time range, except for the 8 nm a-$SrTiO_3$ film at high modulation frequencies (correlation of about −0.8), so they can be determined separately for most samples (Supplementary Information S3 and S4). Because the thermal penetration depth in the Si substrate can be comparable to the mean free paths of the heat-carrying phonons in Si, heat transport in the substrate can be partly quasi-ballistic. We therefore fitted the time-domain thermoreflectance phase data at each of the five modulation frequencies (5.40, 7.10, 8.70, 10.0, and 12.0 MHz) independently and used the average of the five fitted values as the representative value.

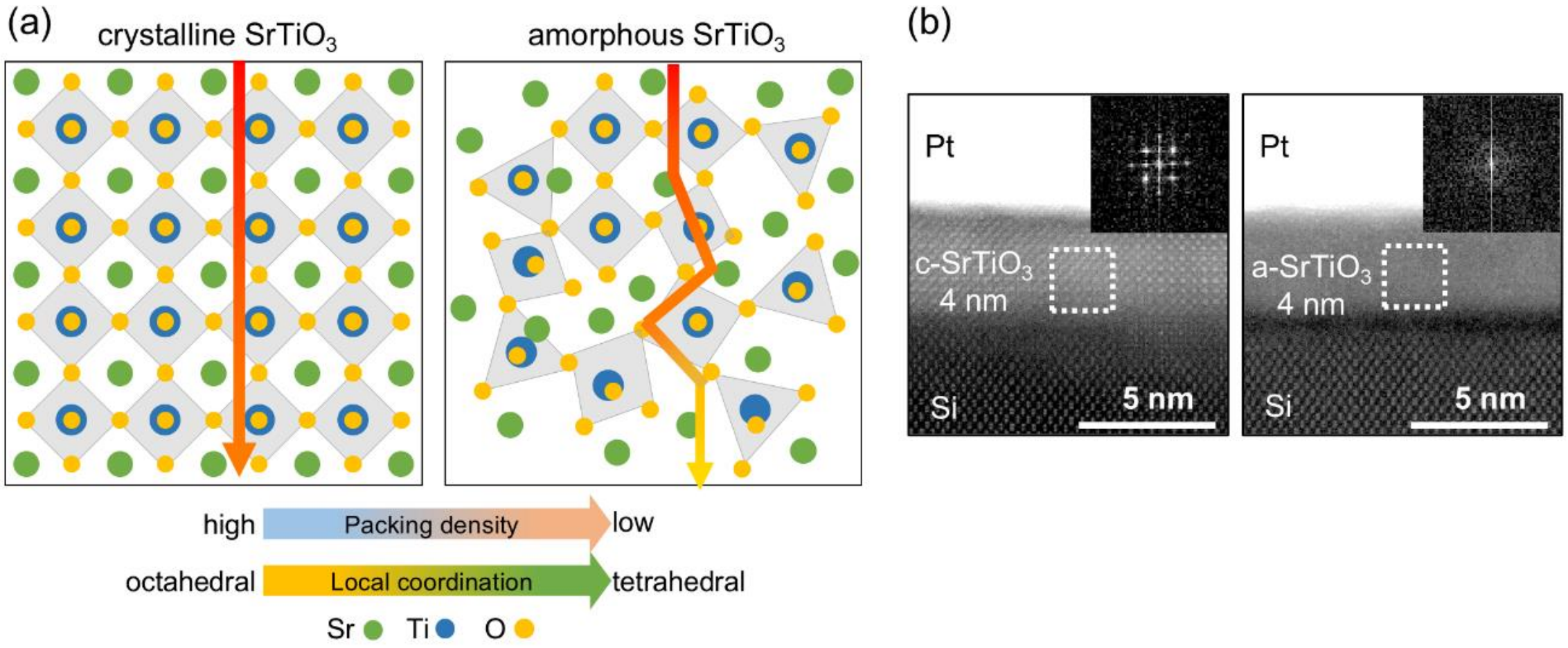

**Figure 1. Structural properties of crystalline and amorphous $SrTiO_3$ (c-$SrTiO_3$ and a-$SrTiO_3$, respectively).** (a) Structural comparison between c-$SrTiO_3$ and a-$SrTiO_3$. Relative to c-$SrTiO_3$, a-$SrTiO_3$ has a higher fraction of tetrahedral sites and a packing density lower by about 25%[11]. (b) Transmission electron microscope images of 4 nm thick c-$SrTiO_3$ and a-$SrTiO_3$ films on Si (100). The c-$SrTiO_3$ film was crystallized at 490 °C after deposition, whereas the a-$SrTiO_3$ film was deposited at 150 °C without a crystallization step. Insets are diffraction patterns for the areas marked with dotted squares. An interlayer ($SiO_x$ or SrTiSiO silicate; Supplementary Information S2) is present at the interface between the $SrTiO_3$ film and the Si substrate.

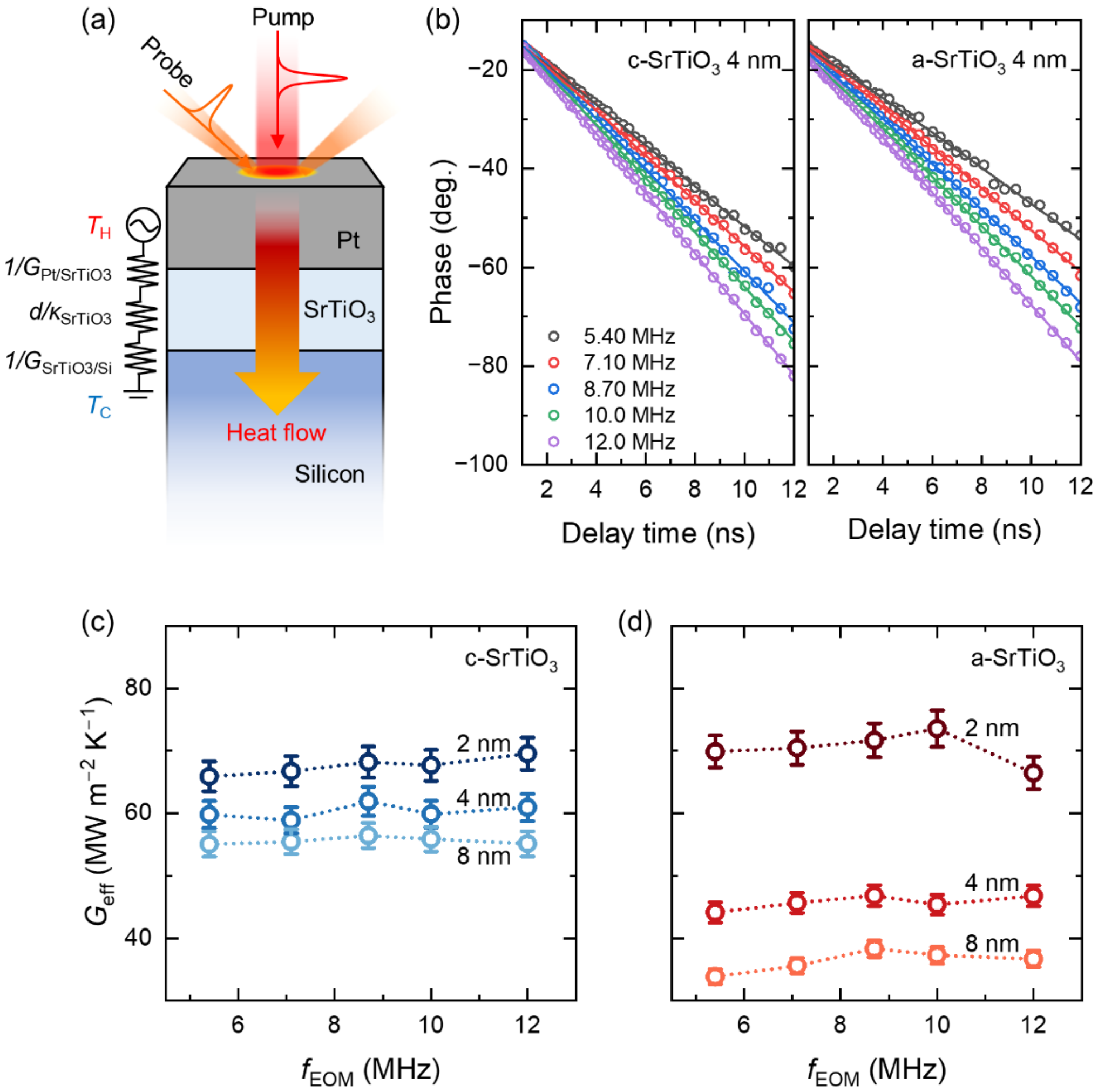

**Figure 2. Effective thermal boundary conductance ($G_{eff}$) determined from time-domain thermoreflectance measurements.** (a) Schematic of the time-domain thermoreflectance measurement on a Pt/$SrTiO_3$/Si sample. $G_{eff}$ is the inverse of the total thermal resistance, which is the sum of the two interface thermal resistances and the thermal resistance of the $SrTiO_3$ layer ($1/G_{Pt/SrTiO_3} + d/\kappa_{SrTiO_3} + 1/G_{SrTiO_3/Si}$). (b) Time-domain thermoreflectance phase signals of 4 nm thick $SrTiO_3$ films measured at five electro-optic modulator frequencies ($f_{EOM}$). Solid lines are the best-fit curves obtained using the heat diffusion equation for the multilayer stack. (c) Extracted $G_{eff}$ values for c-$SrTiO_3$. (d) Extracted $G_{eff}$ values for a-$SrTiO_3$. Note that the 8 nm thick a-$SrTiO_3$ film is partially crystalline.

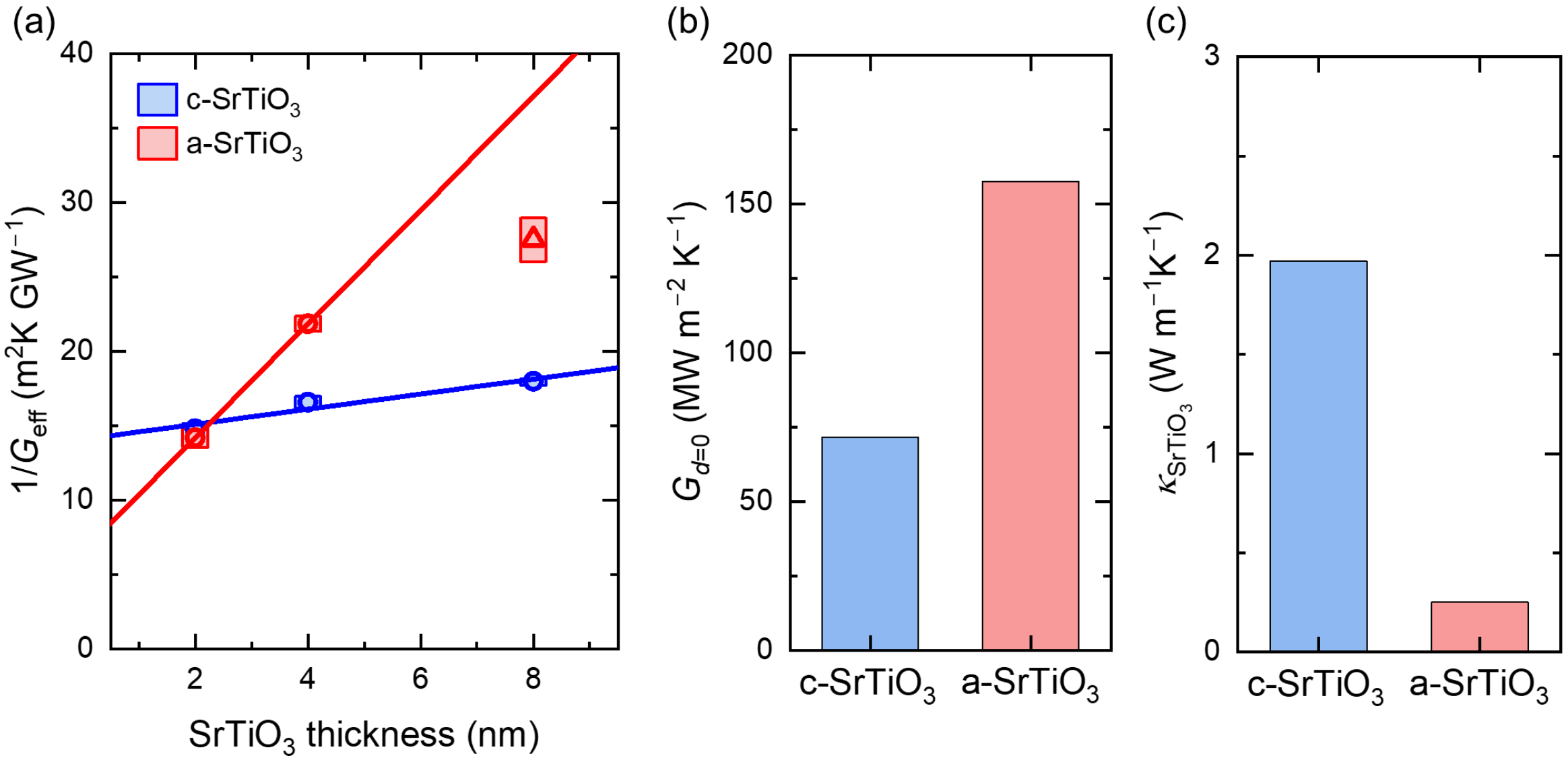

**Figure 3. Series resistor model analysis result for the effective thermal boundary resistance ($1/G_{eff}$).** (a) $1/G_{eff}$ as a function of the $SrTiO_3$ thickness, averaged over the five modulation frequencies, with linear fits using the series resistor model. For each sample, the open circle marks the average over the five modulation frequencies, and the top and bottom of the rectangle mark the maximum and minimum values among them. The 8 nm a-$SrTiO_3$ film (triangle), which is partially crystalline and not fully amorphous, is excluded from the linear fit. (b) Zero-thickness conductance $G_{d=0}$, obtained from the y-intercept of the linear fit in (a). (c) Thermal conductivity of $SrTiO_3$, $\kappa_{SrTiO_3}$, obtained from the inverse slope of the linear fit in (a). For c-$SrTiO_3$ the fit uses all three thicknesses; for a-$SrTiO_3$ it uses the 2 and 4 nm films.

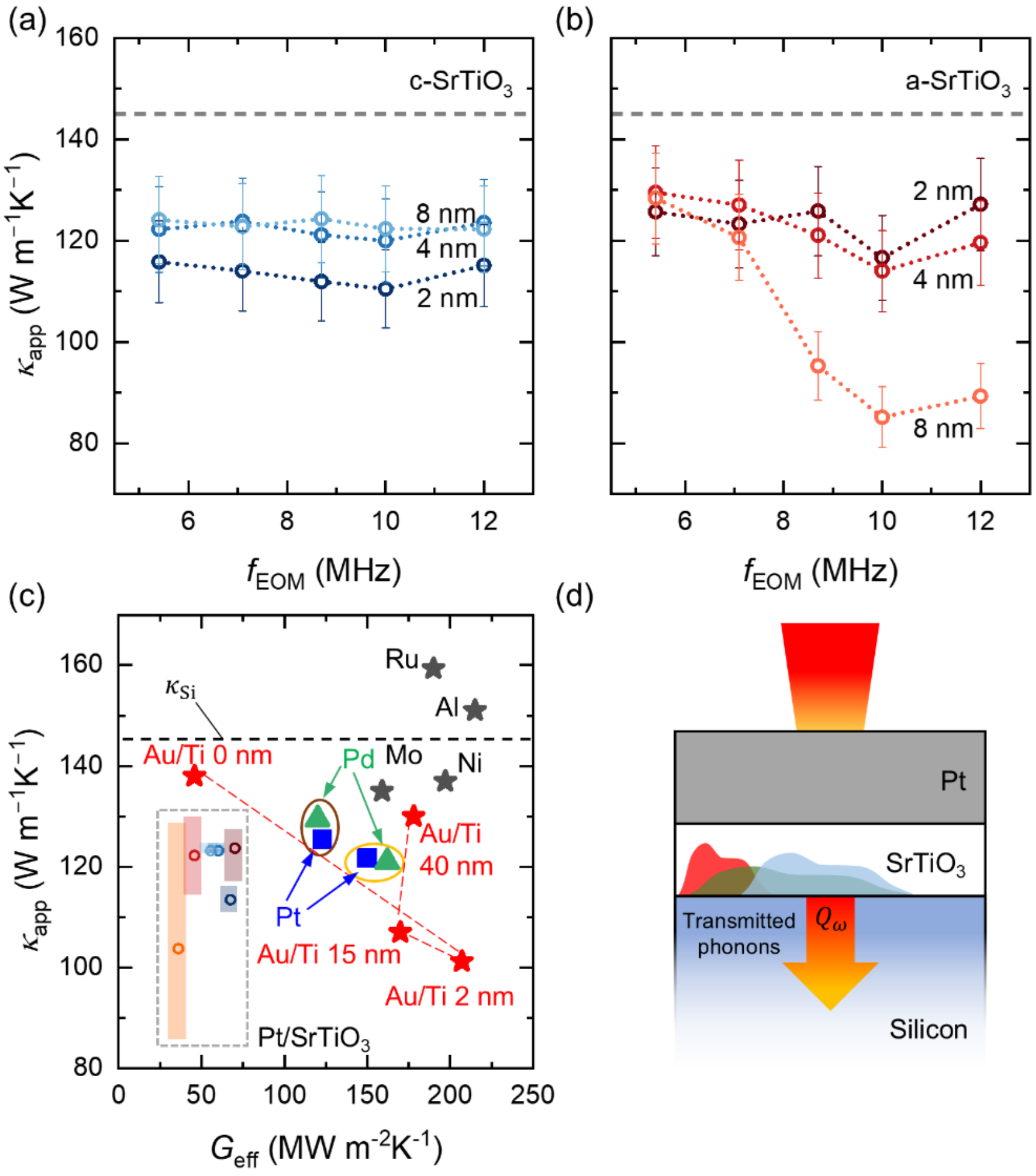

**Figure 4. Apparent thermal conductivity ($\kappa_{app}$) of Si substrates**. (a, b) $\kappa_{app}$ values for the c-$SrTiO_3$ and a-$SrTiO_3$ samples. The 8 nm a-$SrTiO_3$ film, which is partially crystalline and not fully amorphous, exhibits a distinct variation of $\kappa_{app}$ with $f_{EOM}$. (c) Comparison of $\kappa_{app}$ and $G_{eff}$ with data in literature[29]. (d) Schematic showing the heat flux spectrum ($Q_\omega$) produced by the phonon transmission spectrum across the $SrTiO_3$ thin films. In (c), the $SrTiO_3$ samples of this work are shown in the gray dashed box; the open circle marks the average of $\kappa_{app}$ and $G_{eff}$ over the five modulation frequencies, and the top and bottom of each rectangle mark the maximum and minimum $\kappa_{app}$ among them. The rectangle width is for visibility only; the range of $G_{eff}$ among the five frequencies is smaller than the symbol and is not shown.

## Author Contributions

D.G.J. and Y.J.J. contributed equally to this work. D.G.J., Y.J.J., and J.S.L. conceived the idea, designed the research, analyzed the results, and drafted the manuscript. D.G.J. and Y.J.J. performed the experiments. D.J.K. and C.D. provided the samples. J.S.L. supervised the project.

## Acknowledgments

D.G.J., Y.J.J., and J.S.L. acknowledge support from the Korea government (MSIT) No. RS-2026-25549743 and RS-2026-25508298.